\documentclass[journal=jctcce,manuscript=article]{achemso}
\usepackage[T1]{fontenc} % Use modern font encodings
\usepackage{bm}
\usepackage[symbol]{footmisc}
\usepackage{amssymb} % provides \gtrsim
\usepackage{enumitem}

\usepackage{mycommands}
\DeclareMathOperator{\erf}{erf}

\makeatletter
\renewcommand*{\acs@author@fnsymbol@symbol}[1]{%
\ifcase #1 {}
    \fi
}

\author{Daniele Furlanetto}
\affiliation[ETHZ]
{Institute of Molecular Physical Science, ETH Zürich, 8093 Zürich, Switzerland}
\email{daniele.furlanetto@phys.chem.ethz.ch}
\author{Jeremy O. Richardson}%%%%%%%%%%%%%%%%%%%%%%%%%%%%%%%
\email{jeremy.richardson@phys.chem.ethz.ch}
\affiliation[ETHZ]
{Institute of Molecular Physical Science, ETH Zürich, 8093 Zürich, Switzerland}

\title[Frustrated Hops]
  {An Improved Prescription for Frustrated Hops in Surface Hopping and MASH}


\begin{document}


\begin{abstract}
The nonadiabatic dynamics of molecules transitioning between electronic states can be described by mixed quantum--classical methods such as surface hopping.
In order to conserve energy, the classical nuclei experience an impulsive force when hopping between potential energy surfaces leading to a rescaling of the momentum.
%However, multiple algorithms have been proposed for how to treat an unsuccessful hopping attempt, called a frustrated hop, including reflecting the momentum.
However, current approaches disagree about whether or not to reflect the momentum at an unsuccessful hopping attempt, called a frustrated hop.
In this article, we highlight problems with current approaches and present a new formulation that improves results for scattering probabilities, equilibrium populations, electron-transfer rates, and vibrational dephasing for both standard surface hopping as well as for the mapping approach to surface hopping (MASH).
The key development is the introduction of electronic-coherence rotations instead of nuclear-momentum reflections depending on whether one is in the high or low nonadiabatic-coupling regime.
This improved approach is easily implemented into existing surface-hopping code, allows for on-the-fly electronic-structure calculations, and does not influence the computational cost of the simulation.
\end{abstract}

\begin{tocentry}
    \includegraphics{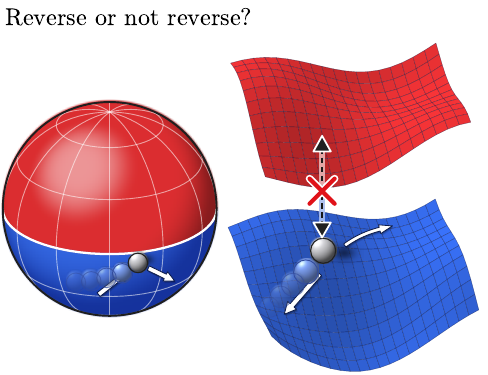}
\end{tocentry}

%Some journals require keywords: these normally should be given immediately after the abstract.

\section{Introduction}
% Broad introduction
The nonadiabatic dynamics of photoexcited molecules are of fundamental interest because of their impact in chemical synthesis,\cite{albini2010handbook,yoon2010visible} biological processes,\cite{vision_CIs} and medical advancement.\cite{photomedicine} Theoretical studies are an invaluable source of information but require approximations to make computational simulations of complex molecules manageable.\cite{NonadiabaticBook} Surface hopping is a widely used mixed quantum--classical approach for efficiently simulating nonadiabatic dynamics of molecular systems\cite{Tully2012perspective}. In this method, trajectories evolve on a single adiabatic potential energy surface (PES) and change their active state according to a hopping algorithm.

% MASH
The mapping approach to surface hopping (MASH),\cite{MASH,MASHreview} has recently emerged as an alternative to the commonly used fewest-switches surface hopping (FSSH).\cite{Tully1990hopping,Subotnik2016review} 
In particular, it has deterministic equations of motion rather than stochastic hops and in this way avoids the problem of inconsistency between the active state and the electronic coefficients, which can plague FSSH\@.\cite{Granucci2007FSSH}
MASH is derived from a short-time limit of quantum mechanics,\cite{MASH,MASHreview} obeys detailed balance\cite{thermalization} and has been shown to fix known problems of FSSH with computing nonadiabatic rates\cite{MASHrates,MASHTPS}
or in simulating coherences.\cite{Mannouch2024coherence,MASHcoh}
Moreover, it maintains all the advantages of an independent-trajectory method, allowing a first-principles on-the-fly simulation of complex molecular systems in full dimensionality.\cite{Mannouch2024MASH,cyclobutanone,TDMASH}

% Introduce momentum rescaling
Although much of our discussion is equivalent for both these flavors of surface hopping, the MASH formulation offers some extra insight that would not have been obvious from the traditional FSSH approach.
In both methods, the nuclear momenta must be rescaled after a hop to conserve the total energy.
% standard momentum rescaling algorithms
%In order to have a size-consistent treatment, only the kinetic energy along a predetermined direction is available.\cite{Barbatti2021,Toldo2024FSSH}
Although a number of algorithms have been proposed,
such as rescaling along the
gradient-vector difference\cite{Barbatti2014newtonX,JADE,Barbatti2021,Toldo2024FSSH} % only when nac not available
or a weighted direction according to the transition-density matrix\cite{Eduarda2025},
or even non-size-consistent
isotropic rescaling %(which is not size consistent)
\cite{Tapavicza2007,Mai2018SHARC},
it is well established that the most reliable approach is to rescale the momenta along the direction of the nonadiabatic-coupling (NAC) vector.\cite{Tully1990hopping,MASH}
%Although there are more arguments in favour of NAC direction than just size-consistency, which would also be achieved with rescaling along gradient for instance.
%However, the nonadiabatic coupling is not easily available for certain electronic-structure methods, and although wavefunction overlaps can be used for the electronic evolution,\cite{Plasser?,Levine?,MASHEOM} it is no longer clear how to rescale the momentum.
%\red{However, in cases where the nonadiabatic coupling vector is not easily available, alternative proposals have been made.} % for certain electronic-structure methods, and although wavefunction overlaps can be used for the electronic evolution,\cite{Plasser?,Levine?,MASHEOM} it is no longer clear how to rescale the momentum.
%\red{However, in order to save computational expense of evaluating the NAC, %nonadiabatic coupling vector,
%alternative proposals have been made,} % for certain electronic-structure methods, and although wavefunction overlaps can be used for the electronic evolution,\cite{Plasser?,Levine?,MASHEOM} it is no longer clear how to rescale the momentum.
%It is known that rescaling the total kinetic energy\cite{Mai2018SHARC,Tapavicza2007}, is not size-consistent, and thus proposals have been made to use the
%\red{such as an isotropic rescaling (which is not size consistent)\cite{Tapavicza2007,Mai2018SHARC},
%or rescaling along the}
%gradient vector difference\cite{Barbatti2014newtonX,JADE,Barbatti2021,Toldo2024FSSH} % only when nac not available
%or a \red{weighted direction} according to the transition density matrix\cite{Eduarda2025}.
In this work, we will %present further evidence %that these approaches are not sufficient to
%that rescaling along the NAC is %the \emph{only} approach which
%is both size consistent and leads to a correct treatment of detailed balance.}
%assume that the NAC can be evaluated
%and explain why this option leads to superior results to the alternatives.
therefore use the NAC direction consistently.
%}

% Frustrated hops
More interestingly, the hopping algorithm can sometimes attempt a transition to a state that cannot be reached with the available kinetic energy.
In these cases, since the kinetic energy cannot be negative, the trajectory must remain on the lower adiabatic surface.
This situation is known as a frustrated hop. 
It is also well-established that one should abort a hop in this case, so as to conserve energy.
However, multiple suggestions have been made in the literature about how to treat the nuclear momenta.

% Literature: how to deal with frustrated hops
In Ref.~\citenum{HammesSchiffer1994FSSH}, Hammes-Schiffer and Tully proposed to reverse the momentum along the nonadiabatic-coupling direction, in order to account for the ``Pechukas force'' that acts at the attempted hop\cite{Tully1991}. However, M\"uller and Stock\cite{Mueller1997FSSH} obtained improved results in their simulations by not reversing the momentum at frustrated hops (a method we call \mbox{$0$-FSSH}), in order to avoid overdamping the vibrations.
Later, Jasper and Truhlar\cite{Jasper2003FSSH} suggested to reflect the momenta only in specific cases, according to the projections of the momentum and of the gradient of the excited PES on the nonadiabatic-coupling direction, as this was found to lower the calculated errors in ro-vibronic scattering probabilities in a set of 21 model atom--diatom collisions compared with an exact benchmark. The current consensus appears to be to use this hybrid approach, which we refer to as \mbox{$\nabla V$-FSSH}.\cite{Subotnik2016review,Jain2022FSSH}
It has been claimed that momentum reversal improves thermal rate constants,\cite{Jain2015hopping2} and equilibrium populations,\cite{Sifain2016} although it is believed to worsen the consistency between electronic population and active state\cite{Jasper2003FSSH}.

%\cite{Tapavicza2011}Turbomole, NAC rescaling
%\cite{Ant2023} Ant, Truhlar, NAC rescaling
%\cite{JADE} Jade, NAC when available, momentum direction otherwise
%\cite{Barbatti2014newtonX} Newton-X NAC when available, otherwise gradient difference, otherwise momentum direction
%\cite{Gardner2022} Not reverse when frustrated hops.

%examples rescaling total kinetic energy\cite{Tapavicza2007}
% \cite{Eduarda2025} rescaling according to contribution to transition density matrix

% check:  Fewest Switches Adiabatic Surface Hopping As Applied to Vibrational Energy Relaxation

% Our suggestion in this article
In this work, we reassess the question of how to treat frustrated hops in both FSSH and MASH\@.
We first study a simple model where reflections can only occur via frustrated hops, and we test whether momentum reversal provides a reasonable approximation to the nonclassical reflections that occur in quantum-mechanical scattering.
We find that all previous suggestions lead to unphysical results in certain regimes and suggest a new approach with fixes the most significant pathologies.
% Final claim
We then demonstrate in a series of examples that the new approach gives consistently improved results for scattering simulations, detailed balance and electron-transfer rates as well as photoinduced vibronic dynamics.
In particular, we provide another twist in the tale of whether or not FSSH recovers detailed balance,\cite{Parandekar2005equilibrium,Schmidt2008equilibrium,Subotnik2016review}
and prove that it does, as long as frustrated hops are correctly treated.
We therefore recommend that all future FSSH and MASH simulations use the new procedure.

\section{Non-classical reflections}
% Why parallel surfaces
To assess whether reflections caused by frustrated hops are physical, we study a system with two constant adiabatic potentials coupled through a Gaussian nonadiabatic coupling (similar to a model of Ref.~\citenum{PSSH2009}).
% what happens in SH
For this system, the Born--Oppenheimer approximation predicts complete transmission on the active PES, whereas nonadiabatic quantum dynamics could lead to reflections caused by the coupling between the states.
% QM reflection
These non-classical reflections are similar to those well known in quantum mechanics when scattering over the top of a square barrier or square well.
% Are frustrated hops good for scattering properties?
One might hypothesize that the momentum reversal at frustrated hops in surface-hopping methods could capture such non-classical reflections.
% what we can lern
We will test this hypothesis in the following and, based on our findings, propose an improved treatment of frustrated hops.

\subsection{Parallel adiabatic surfaces}
% potential definition
The model system is defined via the diabatic potential energy matrix $\hat{V}(q)$:
\begin{subequations}
\begin{align}
    \hat{V}(q) &= \varepsilon
    \begin{pmatrix}
        \cos2 \theta (q) &  \sin2 \theta (q) \\
        \sin2 \theta (q) & -\cos2 \theta (q)
    \end{pmatrix}\\
    \theta(q) &= \frac{\pi}{4}\left[\erf\left(\frac{x}{\sigma}\right) + 1\right]\\
    d_{01}(q) &= \frac{\mathrm{d}\theta}{\mathrm{d}q} = \frac{\sqrt{\pi}}{2\sigma}\exp\left[-\left(\frac{x}{\sigma}\right)^2\right]
\end{align}
\end{subequations}
where $\theta(q)$ is the rotation angle between adiabatic and diabatic basis states, and $d_{01}(q)$ is the nonadiabatic coupling. The eigenvalues of $\hat{V}(q)$ define the adiabatic potential energy surfaces. They are independent of $q$ and equal to $\pm \varepsilon$.
The mass of the system is $m=2000$\,a.u., the energy levels are parametrized by $\varepsilon = 0.01$\,a.u., and we study two cases with either broad ($\sigma=0.2$\,a.u.) or narrow ($\sigma=0.05$\,a.u.) coupling. The numerically exact quantum-mechanical results are computed using the log-derivative approach.\cite{Mano1986logderivative,Alexander1989logderivative} Surface-hopping trajectories are initialized on the lower state from the initial position $q_{\text{init}}=-10\sigma$ with positive momentum and are propagated until they move further than $10\sigma$ from the origin.

\begin{figure}
    \centering
    \includegraphics{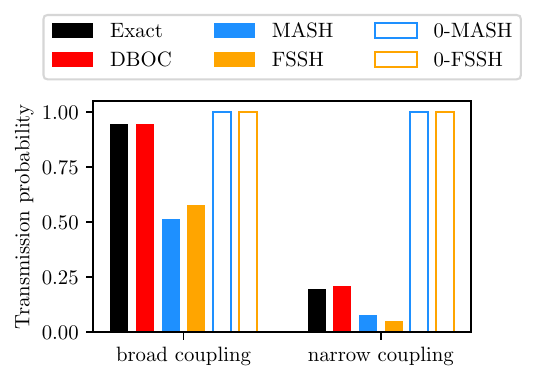}
    \caption{Lower-state transmission probability for a kinetic energy of 0.01\,a.u., with either $\sigma=0.2$ (broad nonadiabatic coupling) or $\sigma=0.05$ (narrow nonadiabatic coupling).}
    \label{fig:barchart}
\end{figure}

% initial conditions
Figure~\ref{fig:barchart} shows the results obtained from the various methods for the transmission probability on the lower surface for a particle incoming with a fixed kinetic energy of 0.01\,a.u. This energy is insufficient to transition to the upper surface, such that the upper states are closed channels for the scattering calculation and the only possible outcomes are transmission or reflection on the lower state.
% methods used
According to the exact coupled quantum calculations, there is a high probability of transmission in the case of broad coupling, whereas for narrow coupling, reflection is more likely. This can be explained by performing adiabatic quantum-mechanical scattering calculations on the ground-state PES including the diagonal Born--Oppenheimer corrections (DBOC) $\hbar^2d_{01}(q)^2 / 2m$ in both regimes, which agree closely with the exact results. % agree closely with the DBOC simulations.

Mixed quantum--classical dynamics are performed both with (FSSH and MASH) and without (\mbox{$0$-FSSH} and \mbox{$0$-MASH}) momentum reversal at frustrated hops. Of course, both \mbox{$0$-FSSH} and \mbox{$0$-MASH} lead to 100\% transmission probability as there is no opportunity for their momenta to reverse, whereas reflection is possible in FSSH and MASH due to frustrated hops.
% Barchart results, first 
With $\sigma = 0.2$ (broad coupling), the exact results are well approximated by \mbox{$0$-FSSH} and \mbox{$0$-MASH}, while with $\sigma=0.05$ (narrow coupling), they are better described by FSSH and MASH\@.
% Suggestion for the future
These results suggest that both reversal and non-reversal prescriptions can be useful to describe nonadiabatic dynamics in different regimes. At first sight, this might lead one to think that an hybrid approach such as \mbox{$\nabla V$-FSSH} could be the answer. However, these regimes cannot be distinguished by the gradient of the excited state. Instead, our findings indicate that the relevant factor is the size of the DBOC. % defined as $\hbar^2 d_{01}^2(q) / 2m$.

\subsection{Treatments of frustrated hops}
% General condition for frustrated hops
In this section, we consider the requirements for a valid frustrated-hop procedure and enumerate the various possible solutions, suggesting a new approach based on the findings of the previous section.
% Examples without energy conservation
First, we should acknowledge that in the literature, there are methods where energy conservation is not imposed on individual trajectories; instead the surplus energy can be exchanged between coupled trajectories\cite{Martens2016CSH,Ibele2026} or obtained from an external environment\cite{MASHRedfield,Dou2015,Wang2020} or field\cite{Bajo2014,Perez2023}. Moreover, Martens\cite{Martens2019QTSH} does not enforce energy conservation for each trajectory, but rather only requires it to be conserved on average over the ensemble.
% Energy conservation is imposed
However, we choose to enforce energy conservation for individual trajectories, which is necessary for our algorithm to obey detailed balance. % obtaining by construction the energy conservation of the ensemble maintaining independent trajectories.
Therefore, after a forbidden hop, trajectories must conserve the total energy, and because they must continue to evolve on the lower PES, this means that the kinetic energy should be unchanged in both FSSH and MASH\@.
However, this places no restrictions on whether or not the momentum should be reflected, nor in which direction the reflection should be applied. Moreover, the comparison with the quantum--classical Liouville equation (QCLE)\cite{Kapral2016FSSH} does not offer a clear indication on how to treat frustrated hops.

We argue that, at a frustrated hop, it is important to consider not just the fate of the momenta, but also the subsequent evolution of the electronic population. In both FSSH and MASH, the electronic populations are governed by the equations of motion
\begin{subequations}
\begin{align}
    \Dot{\rho}_{ii} &= \sum_{j} B_{ij}\label{eq:population_derivative}\\
    B_{ij} &= - 2\operatorname{Re}\left[\frac{\mathbf{d}_{ij}(\mathbf{q})\cdot \mathbf{p}}{m}\rho_{ij}\right]
    \label{eq:coupling}
\end{align}
\end{subequations}
where $\mathbf{q}$ and $\mathbf{p}$ are the nuclear positions and momenta, and $m$ is the mass (assuming that the system is mass-weighted such that all degrees of freedom have the same mass). The electronic wavefunction $\vert \psi\rangle$ is expanded onto the adiabatic states $\vert i\rangle$ as $\vert\psi\rangle = \sum c_i\vert i\rangle$, where $c_i$ are the expansion coefficients. $\rho_{ij} = c_i^*c_j$ is the electronic density-matrix element, $B_{ij}$ is the population flux, and $\mathbf{d}_{ij} = \langle i\vert\nabla\vert j\rangle$ is the nonadiabatic-coupling (NAC) vector between the adiabatic states $\vert i\rangle$ and $\vert j\rangle$. MASH is traditionally written in terms of a spin vector on the Bloch sphere, which is completely equivalent to this wavefunction formalism for a two-state system. Full descriptions of the propagation algorithms are available in the literature for FSSH\cite{Jain2022FSSH,Mai2018SHARC} and MASH\cite{MASHEOM}.

% MASH electronic dynamics and active state definition
In the standard MASH method (valid for two-state systems), the active state is determined by the electronic state with the highest population.
Hops up are attempted when the population of the upper state increases beyond 50\%.
Therefore, if the hop is frustrated, and the system is to remain in the lower state, the population of the upper state cannot continue to increase, and a change in sign of $\Dot{\rho}_{ii}$ is clearly necessary to maintain internal consistency.

% FSSH internal consistency
In FSSH, the active state is not determined directly by the electronic population, but it is nonetheless important to decrease the electronic population after a frustrated hop.
Otherwise, the population of the inaccessible state would continue to increase even though the trajectory remains on the lower state,
leading to a significant inconsistency between the active states and electronic populations.
The fewest-switches algorithm\cite{Tully1990hopping} uses a hopping probability from state $i$ to state $j$ defined as:
\begin{equation}
    T_{i\rightarrow j} = \max\left\{-\frac{B_{ij}}{\rho_{ii}}, 0\right\}
    \label{eq:FSSH_jump_prob}
\end{equation}
This probability was constructed such that the ensemble of active states follows the population evolution $\rho_{ii}$ using the minimum number of hops.
Importantly, if the population flux $B_{ij}$ from the active state $i$ to the inaccessible state $j$ is made negative, then the hopping probability is zero.

% Change sign of derivative population
Therefore in both FSSH and MASH, we wish to change the sign of the population flux $B_{ij}$, which, according to Eq.~\ref{eq:coupling}  can be done in different ways:

\begin{enumerate}[label=(\roman*)]
    \item Change the sign of $\mathbf{p}$.  One can either swap the sign of the entire vector or reflect only the component in the direction of $\mathbf{d}_{ij}$.  Only the latter is size-consistent. %, which is.  % Note that reflecting in other directions may not be sufficient.
    
    \item Change the position $\mathbf{q}$ in order to change the sign of $\mathbf{d}_{ij}(\mathbf{q})$. This is difficult if not impossible, since it implies solving nonlinear equations. Moreover, it introduces nonlocality in the coordinate space, and is thus not recommended.
    
    \item Change the sign of the coherences, $\rho_{ij}\rightarrow -\rho_{ij}$. 
    
    \item Add a phase to the wavefunction, leading to a change in the sign of $\mathbf{d}_{ij}$. This approach is equivalent to the previous point, but would additionally require a corresponding unitary transformation of the observable operators.
    
    \item Change the sign of the mass. This is equivalent of changing the sign of all forces in the nuclear dynamics, possibly transforming bounded potentials to unbound ones and \textit{vice versa}, and is thus not recommended.
\end{enumerate}

% momentum rescaling
The traditional FSSH approach suggested by Hammes-Schiffer and Tully\cite{HammesSchiffer1994FSSH} corresponds to (i) with rescaling along the nonadiabatic-coupling direction $\mathbf{d}_{ij}$. Note that reflecting the momentum along any direction other than the nonadiabatic coupling (e.g., the gradient difference\cite{Hack1999,Barbatti2014newtonX}) could be insufficient to reverse the population flux, depending on the angle with the nonadiabatic coupling $\mathbf{d}_{ij}$. This is especially problematic near a symmetric conical intersection, where these two vectors are orthogonal. Note that (regardless of the direction), this approach also modifies the population flux to other states.

% What other people did
Müller and Stock\cite{Mueller1997FSSH} proposed an alternative approach to alleviate the vibrational dephasing they observed, in which they never reflect the momenta at frustrated hops ($0$-FSSH). Note that this algorithm does not change the population flux $B_{ij}$ and thus leads to inconsistencies. Jasper and Truhlar\cite{Jasper2003FSSH} proposed the hybrid scheme \mbox{$\nabla V$-FSSH} in which the nuclear momentum along the nonadiabatic-coupling direction is reflected when the force on the target state would lead to a classical reflection, i.e., the momentum has a positive component along the excited-state gradient. Other similar variants of \mbox{$\nabla V$-FSSH} are also used.\cite{Jain2015hopping2}. Like $0$-FSSH, these hybrid approaches lead to inconsistency when the momentum is not reversed.

Of the five possible solutions, the most promising alternative to momentum reflection is option (iii).
% What is coherence rotation (3)
This sign-change of the coherences is equivalent to a unitary rotation of the density matrix by an angle $\pi$, and we therefore call this ``coherence rotation.'' In practice, we apply the transformation $c_j \rightarrow -c_j$ on the target state, in order to not modify the coherence between the active state and all the other states (in a multi-state system).
% How it is in MASH
In two-state MASH, this is equivalent to a $\pi$-rotation of the spin vector around the $z$-axis, or alternatively the inversion $\mathbf{S}\rightarrow - \mathbf{S}$, because $S_z = 0$ at an attempted hop.

% Our proposal
In this work, we propose to use a mixture of (i) and (iii), calling the resulting methods \mbox{$\pi$-FSSH} and \mbox{$\pi$-MASH} due to the coherence rotation. By default, we use procedure (iii). However, in order to capture the reflections in the narrow-coupling limit, (i) is used when the DBOC is larger than the kinetic energy
\begin{subequations} \label{eq:criterion}
\begin{align}
    \frac{p^2}{2m}&<\frac{d_{ij}^2}{2m}
%    \intertext{or for a multidimensional system}
%    \left(\mathbf{p}\cdot\mathbf{d}_{ij}\right)^2 &< ||\mathbf{d}_{ij}||^4
\end{align}
For multidimensional systems, we compare the available kinetic energy in the direction of the NAC, obtaining the size-consistent %and unit-independent 
treatment:
\begin{align}
        \left(\mathbf{p}\cdot\mathbf{d}_{ij}\right)^2 &< ||\mathbf{d}_{ij}||^4
\end{align}
\end{subequations}
Note that although we refer to this term as the DBOC, in practice we only require the square of the NAC, which is the same thing for a strictly two-state system, but may differ slightly in general. %. In a multistate system with two strongly-interacting states (i.e. around a conical intersection), the first order NAC matrix element is the main component of the DBOC, allowing to neglect further state contributions.
In this way, we are only required to compute the NAC at attempted hops, and never the full DBOC, so it is no more expensive than an ordinary FSSH or MASH simulation.%
\footnote{One might think that an alternative way to account for reflections would be by explicitly including the DBOC along with the adiabatic PES\@. However, in addition to the computational cost it would require, this approach is not consistent with the kinematic picture ($\mathbf{p}=m\Dot{\mathbf{q}}$) used in FSSH and MASH, and has been shown to worsen the results.\cite{Gherib2016} In particular, near conical intersections the DBOC diverges leading to a ``correction'' that completely modifies the PES properties, and reduces the transition through conical intersections.}
For comparison, we also define the \mbox{$0$-MASH} method, which applies (iii) at every frustrated hop in the MASH dynamics, which like \mbox{$0$-FSSH} never reflects momentum. %This is useful for comparisons with \mbox{$0$-FSSH} since neither method reflects momentum at frustrated hops.

% QCLE correlation function
In standard MASH, the momentum-rescaling algorithm was derived directly from the equations of motion, and was considered unique\cite{MASH,MASHreview} in order to agree with the QCLE\cite{Kapral1999QCLE} at first order in time. However, in Appendix A we show that the MASH coherence--momentum correlation function actually agrees with QCLE to first order in time only in the limit of high kinetic energy, while for low momenta, neither MASH nor \mbox{$\pi$-MASH} capture the short-time QCLE dynamics exactly.
% MASH works better anyway at longer times
In practice, these mathematical properties at short times may not be so important, and so we will study the long-time behavior in a number of revealing model systems designed to test various aspects of the frustrated-hop algorithm.

% Integrators
Throughout this article, the nuclear equations of motion for both FSSH and MASH are integrated using the velocity Verlet algorithm\cite{velVerlet} and its generalization when a Langevin thermostat is used\cite{VANDENEIJNDEN2006}. The MASH equations of motion use an adaptive time-step to better locate the hopping position\cite{MASHEOM} when no thermostat is coupled to the system. In both FSSH and MASH, the electronic equations of motion are integrated using wavefunction overlap via the local diabatization algorithm\cite{Plasser2012FSSH,MASHEOM}, except for Sec.~\ref{sec:detailed_balance}, where the nonadiabatic coupling is used since the wavefunction is not available. In each case, the choice of the integrator is made to ensure full convergence of the numerical results, but of course, other integrators can be used, provided a suitable time-step is chosen.

\subsection{Scattering results}
\begin{figure}
    \centering
    \includegraphics{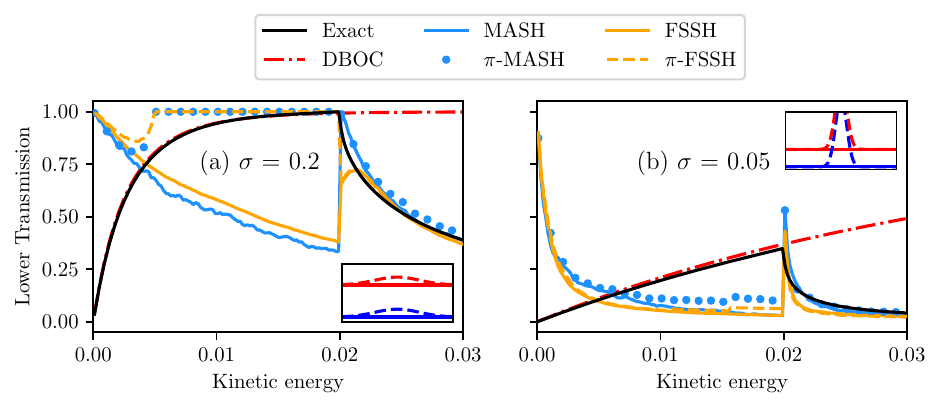}
    \caption{The scattering probability associated with the transmission on the lower adiabatic state as a function of the kinetic energy for two systems with broad and narrow coupling. The insets plot upper and lower adiabatic surfaces (red and blue filled lines respectively) and the surfaces with DBOC (dashed lines).}
    \label{fig:scattering_parallel}
\end{figure}

The system with constant adiabatic potentials is studied in more detail in Fig.~\ref{fig:scattering_parallel}, which plots the transmission probability on the lower surface as a function of the particle kinetic energy.
% Discuss high kinetic energy
The exact quantum-scattering results show that the transmission on the lower state decreases for kinetic energies greater than 0.02\,a.u.
Here, nonadiabatic transitions to the upper state are allowed and become more likely as the momentum increases. All mixed quantum--classical methods treated here correctly capture this behavior.

% discuss low kinetic energy  QM + DBOC
However, for kinetic energy below 0.02\,a.u., the upper state is a closed channel and hops are energetically forbidden. The particle can thus only transmit or reflect on the lower PES\@. For $\sigma=0.2$ (broad coupling), the exact solution shows a transmission probability close to 100\%, except at very low kinetic energy, where non-classical reflections are caused by the diagonal element of the second-order nonadiabatic coupling (as confirmed by the agreement with the DBOC results). In fact, the quantum-mechanical transmission at  kinetic energies below 0.005\,a.u. is caused by tunneling through the Gaussian-shaped DBOC barrier. For $\sigma=0.05$ (narrow coupling), the DBOC barrier is higher than the $2\varepsilon$ energy gap, such that the transmission probability never reaches 100\%.

% FSSH and MASH low kinetic energy
In this region below 0.02\,a.u., FSSH and MASH trajectories reflect because of frustrated hops. However, the dependence of the reflection probability on the energy shows completely different behavior from the exact scattering results: more reflection occurs when the velocity is higher.
% avoid reflection with piSH
We cannot expect to describe tunneling at low energies, and therefore we do not completely recover the reflections, as this is a fundamentally quantum effect arising from the DBOC correction, which has a $\hbar^2$ dependence. However, we can at least remove unphysical reflections caused by frustrated hops in FSSH and MASH using \mbox{$\pi$-FSSH} and \mbox{$\pi$-MASH}, as shown in the significant improvements for results in Fig.~\ref{fig:scattering_parallel}a.

Finally, we note that FSSH and MASH show different behaviors for kinetic energies slightly higher than 0.02\,a.u.  In particular, the MASH transmission probability peaks to 1 while the FSSH transmission probability remains lower (Fig.~\ref{fig:scattering_parallel}a).
The reason is that all MASH trajectories that hop to the upper surface with this energy return to the lower surface.
These trajectories drastically decrease their momentum once they hop to the upper surface; since they have low velocity, their spin vector $\mathbf{S}$ continues to evolve close to the equator of the Bloch sphere and eventually recross to end back on the lower surface.
On the other hand, FSSH trajectories hop according to a probabilistic algorithm; therefore, once a trajectory transitions to the upper state, nothing forces it to return to the lower one, as a slowly varying electronic population is unlikely to hop. %The electronic populations vary slowly as in the MASH dynamics, but these variations do not enforce a hop to the lower surface since the hopping algorithm is not deterministic.

From these results, it is clear that in some cases reversing the nuclear momentum can lead to unphysical scattering probabilities. Although the \mbox{$\pi$-MASH} and \mbox{$\pi$-FSSH} methods still cannot capture the tunneling effects thorough the DBOC, they lead to improved results overall.

%\cite{ultrafast}

\section{Detailed balance}\label{sec:detailed_balance}
% So far 0-FSSH and piFSSH are similar
The scattering results of the previous section show that reversing the momenta at frustrated hops can lead to unphysically high reflection probabilities. However, this test did not probe the importance of replacing the momentum reversals by electronic-coherence rotations, in order to reverse the population flux. %The importance of reversing the population flux %either by reversing the momentum or by rotating the electronic coherence
The necessity of this
is best highlighted by studying the thermalization to equilibrium populations.

% Difference is detailed balance
If the equilibrium populations obtained in the dynamical simulations agree with the Boltzmann distribution, then we say that the method obeys detailed balance. MASH is known to thermalize to the Boltzmann distribution exactly\cite{thermalization},
whereas FSSH was first claimed to obey detailed balance exactly\cite{Parandekar2005equilibrium} but then this claim was later revised
to state that it was reasonably good in practice, but only formally exact in the limits of high nonadiabatic coupling or small adiabatic energy differences.\cite{Schmidt2008equilibrium}
%FSSH, according to Ref.~\citenum{Schmidt2008equilibrium}, captures reasonably well detailed balance in the limits of highly nonadiabatic coupling or low adiabatic energy difference.
Moreover, it has been shown that not reversing the momenta at frustrated hops (as in $0$-FSSH) significantly worsens equilibrium populations.\cite{Sifain2016} %This because the excited-state populations continue to increase after a frustrated hop, leading to an overheated equilibrium, as described below.

In this section, we show that FSSH does actually obey detailed balance after all, as long as frustrated hops lead to population-flux reversal, either through momentum reflection or by coherence rotation. This proof starts from an ansatz for the phase-space density on state $i$:
\begin{align}
    \mathcal{P}_i(\mathbf{q},\mathbf{p},\rho) = \frac{\rho_{ii}}{\mathcal{Z}}\exp\left[-\beta\frac{\mathbf{p}^2}{2m}-\beta V_i(\mathbf{q})\right]
    \label{eq:ansatz}
\end{align}
where %$\mathcal{P}_i$ is the phase-space distribution on the $i$-th PESs,
%$\rho$ is the electronic density matrix in the adiabatic representation,
the normalization factor $\mathcal{Z}$ is the partition function. This ansatz differs in the ground-state distribution from the one proposed in Ref.~\citenum{Schmidt2008equilibrium}. %and leads to the correct nuclear Boltzmann distribution within the PESs \red{what does that mean?}.
Both our ansatz as well as that from Ref.~\citenum{Schmidt2008equilibrium} lead to the correct Boltzmann distribution for the active state.
However, in Appendix B, we demonstrate that only the ansatz proposed in Eq.~\ref{eq:ansatz} is a stationary equilibrium distribution under the FSSH equations of motion.
In this section, we simply obtain the distributions numerically by running long simulations until they thermalize.

%\red{so Schmidt used a different ansatz as well as using 0-FSSH EOMs?}

\begin{figure}
    \centering
    \includegraphics{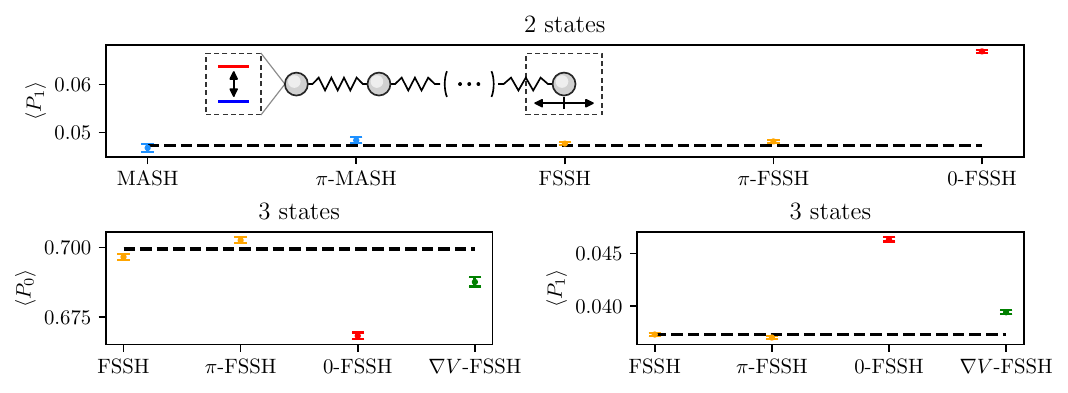} % updated image, still need to add \nabla-V
    \caption{Equilibrium populations for MASH, \mbox{$\pi$-MASH}, FSSH, \mbox{$\pi$-FSSH}, \mbox{$0$-FSSH} and \mbox{$\nabla V$-FSSH} compared with the Boltzmann population (black dashed line). The two-state system is thermalized at $T$=1387\,K, while the three-state system is thermalized at $T$=1600\,K. Statistical error bars represent the standard error. As the populations sum to one, the results of the remaining state can be easily inferred.}
    \label{fig:TullyChain_population}
\end{figure}

%\begin{figure}
%    \centering
%    \includegraphics{images/fhp_distribution.pdf}
%    \caption{Normalized histogrammed distribution of population and coherences at attempted hops in the two-state system.}
%    \label{fig:distribution_fhp}
%\end{figure}
\begin{figure}
    \centering
    \includegraphics{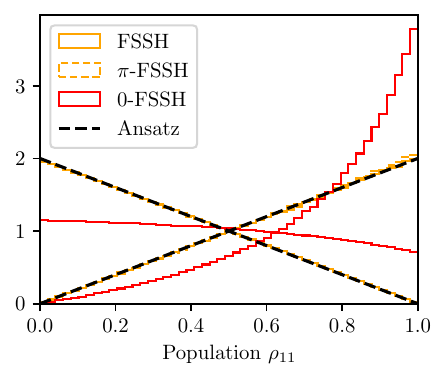}% updated image
    \caption{Normalized histogrammed distributions of excited- and ground-state populations for fewest-switches methods in the two-state system. The theoretical distribution described in Eq.~\ref{eq:ansatz} is plotted in dashed black.}
    \label{fig:distribution_fhp}
\end{figure}

% System definition
To investigate the equilibrium properties of the various methods, we simulate a linear chain of $L=20$ particles connected through anharmonic springs\cite{Parandekar2006Ehrenfest,Sifain2016}. The potential is defined as
\begin{subequations}
\begin{align}
    V(\mathbf{q})   &= \sum_{i=1}^{L-1} V_\mathrm{M}\left(q_i - q_{i+1}\right)\\
    V_\mathrm{M}(q) &= \Lambda\left(a^2q^2 - a^3q^3 + 0.58a^4q^4\right)
\end{align}
\end{subequations}
The first bead of the chain is coupled to a Langevin thermostat, while the last one is coupled to the electronic states through a constant nonadiabatic coupling $d_{ij}$. The mass of each particle is $m= 12$\,amu, the Langevin friction parameter is $\gamma = 10^{14}$\,s$^{-1}$, $a=4$\,\r{A}$^{-1}$, and $\Lambda=175$\,kJ/mol. For the two-state model $d_{01} = 6$\,\r{A}$^{-1}$ and the energy gap between the two states is $\varepsilon = 34.6$\,kJ/mol. These parameters are consistent with Ref.~\citenum{Schmidt2008equilibrium}.
For the three-state model $d_{01} = -6$\,\r{A}$^{-1}$, $d_{12} = 8$\,\r{A}$^{-1}$, $d_{02} = 0$ and the energies of the three states are $\varepsilon_0 = 0$, $\varepsilon_1 = 39$\,kJ/mol, $\varepsilon_2 = 13$\,kJ/mol. The parameters of the three-state system are consistent with Ref.~\citenum{Sifain2016}. Note that in the three-state model, the population transfer from state $\vert 0\rangle$ to state $\vert 2\rangle$ is only possible via the high-energy state $\vert 1\rangle$.

% dynamics parameters
Trajectories were propagated for 100\,ps starting from the ground state. Figure \ref{fig:TullyChain_population} shows the averaged active-state populations after a thermalization period (2\,ps and 5\,ps for the two- and three-state systems, respectively) and the error bars represent the standard error, taking into account the population autocorrelation time \cite{InteractingElectrons}. 
The populations are determined from the active states, as the coefficient populations would differ significantly from the Boltzmann distribution, as discussed in Appendix B.

% Eq.~population in table
From the results in Fig.~\ref{fig:TullyChain_population}, we conclude that the \mbox{$0$-FSSH} method overestimates the excited-state populations, while other methods which reverse the population flux at frustrated hops are in agreement with the correct Boltzmann distribution. In the three-state system, \mbox{$\nabla V$-FSSH} thermalizes to an intermediate population between FSSH and \mbox{$0$-FSSH}, as expected since it uses a mixture of both prescriptions. The original MASH\cite{MASH} method is only applicable to two-state systems, and so results are not presented for the three-state system. Nonetheless, the various multistate MASH generalizations\cite{unSMASH,Runeson2023MASH,Botticelli2025} could easily incorporate the concept of coherence rotation.

% 0-FSSH is wrong
Following Sifain, Wang and Prezhdo\cite{Sifain2016} the systematic error in \mbox{$0$-FSSH} can be traced to the distribution of electronic coefficients, which shows significant differences from FSSH and \mbox{$\pi$-FSSH}\@.
% Distribution difference
Figure~\ref{fig:distribution_fhp} shows the normalized distribution of electronic-coefficient populations for both states in the two-state model after thermalization.
% population distributions
The population distributions of FSSH and \mbox{$\pi$-FSSH} agree with the ansatz in Eq.~\ref{eq:ansatz}.
However, the population distributions of \mbox{$0$-FSSH} deviate significantly from the other methods; in particular, both the ground- and the excited-state distributions are shifted to higher values. This happens because in \mbox{$0$-FSSH}, the population of the excited state continues to increase after a frustrated hop, encouraging multiple hops to be attempted in sequence. Some of these hops will be successful, increasing the number of trajectories in the excited state and causing an overheated equilibrium. Note that the population distribution of \mbox{$0$-FSSH} agrees with the results in Ref.~\citenum{Schmidt2008equilibrium}, implying that their analysis and conclusions actually only apply to \mbox{$0$-FSSH}, rather than the original FSSH\@.

Overall, the equilibrium populations simulated for this system show the importance of reversing the population flux after a frustrated hop, either through momentum reversal or coherence rotation. Not reversing the population flux leads to higher inconsistency in FSSH and a failure of detailed balance.

\section{Rate theory}
% Why rate theory
Electron-transfer rates in strongly nonadiabatic systems (i.e., weak diabatic coupling $\Delta$) can be predicted by Marcus theory\cite{Marcus1993review,ChandlerET} and are correctly described by MASH \cite{MASHrates}. On the other hand, FSSH suffers from inconsistency between electronic populations and the active state,\cite{MASHrates} which degrades the results when no decoherence corrections are applied\cite{Landry2011hopping,Landry2012hopping,Jain2015hopping1,Jain2015hopping2}. In addition, \mbox{$0$-FSSH} incorrectly predicts a rate proportional to $\Delta$ (rather than $\Delta^2$) in the strongly nonadiabatic limit\cite{Jain2015hopping2}. In this section, we compute the rates with \mbox{$\pi$-FSSH} and \mbox{$\pi$-MASH} and compare them to standard methods.

% System definition
The diabatic potential is defined as
\begin{subequations}  \label{eq:marcus_potential} %
\begin{align}
    \hat{V}(q) &=
    \begin{pmatrix}
        V_+(q) &  \Delta \\
        \Delta & V_-(q)
    \end{pmatrix}\\
    V_{\pm} (q) &= \frac{1}{2}\Omega^2\left(q \pm \sqrt{\frac{\Lambda}{2\Omega^2}}\right) \pm \varepsilon
\end{align} %
\end{subequations}
where $V_\pm(q)$ are Marcus parabolas\cite{ChandlerET} that depend on the mass-weighted solvent polarization coordinate $q$.
The parameters of the model are defined in reduced units with $\hbar=1$, $m$=1, and $\beta$=1, such that $\Omega=1/4$ is the characteristic frequency, $\Lambda=12$ is the Marcus reorganization energy, $\varepsilon=0$ is the reaction driving force for a symmetric reaction, and $\Delta$ is the constant diabatic coupling. This system is coupled to an environment described by a thermal bath at inverse temperature $\beta$, implemented using a Langevin equation with friction coefficient $\gamma=\Omega$.

\begin{figure}
    \centering
    \includegraphics[width=0.5\linewidth]{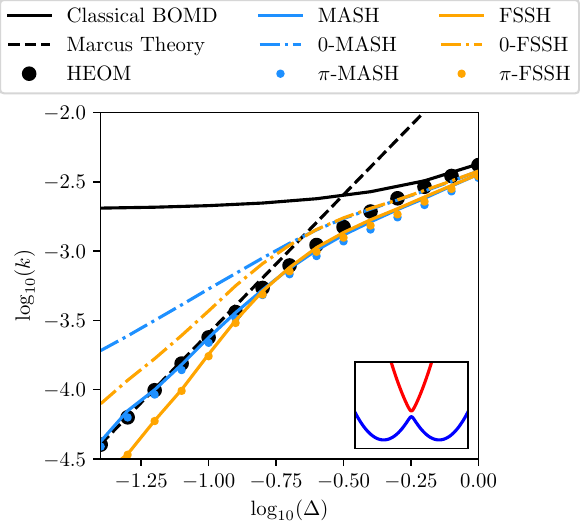}
    \caption{Log--log plot of the rate vs the diabatic coupling for the model in Eqs.~\ref{eq:marcus_potential}. The inset plots upper and lower adiabatic surfaces (red and blue lines respectively) for $\log_{10}(\Delta)=-0.5$.}
    \label{fig:marcus_rate}
\end{figure}

% Marcus and BO rates
In the limit of small diabatic coupling ($\Delta\rightarrow 0$), Marcus theory predicts a rate of
\begin{equation}
    k_\text{MT} = \frac{\Delta^2}{\hbar}\sqrt{\frac{\pi\beta}{\Lambda}}\exp\left[-\beta\frac{\left(\Lambda - \varepsilon\right)^2}{4\Lambda}\right]
\end{equation}
whereas, in the adiabatic limit, the rate can be obtained from classical Born--Oppenheimer molecular dynamics (BOMD, results from Ref.~\citenum{MASHrates}). The exact quantum-mechanical rates are calculated using hierarchical equations of motion (HEOM, results from Ref.~\citenum{MASHrates}). The various mixed quantum--classical rates are calculated from trajectory dynamics after the population reaches a plateau time, as described in Ref.~\citenum{MASHrates}. Note that no decoherence corrections are applied.

% Compare MASH results
In Fig.~\ref{fig:marcus_rate}, MASH results are in good agreement with the HEOM benchmark in both the adiabatic and the nonadiabatic limits. In particular, they recover the Marcus rate in the strongly nonadiabatic regime and the classical Born--Oppenheimer rate in the adiabatic regime.
On the other hand, both \mbox{$0$-MASH} and $0$-FSSH methods lead to a rate that is linearly proportional to $\Delta$ in the $\Delta\rightarrow0$ limit.
This is related to an incorrect description of trajectories with an energy within the adiabatic energy gap $[-\Delta,\Delta]$ at the avoided crossing; these trajectories are guaranteed to reach the product state despite the weak diabatic coupling, which should hinder the transition.
As demonstrated by Jain and Subotnik\cite{Jain2015hopping2}, these trajectories in the weak-friction and strongly nonadiabatic regime have a spurious probability of transmission linearly proportional to $\Delta$:
\begin{equation}
    P = \frac{\int_{-\Delta}^\Delta \mathrm{e}^{-\beta E}\,\mathrm{d}E}{\int_{-\Delta}^\infty \mathrm{e}^{-\beta E}\,\mathrm{d}E} =1-\mathrm{e}^{-2\beta\Delta}\simeq2\beta\Delta
\end{equation}
This transmission probability thus produces a reaction rate linearly proportional to $\Delta$, causing the systematic error in \mbox{$0$-FSSH} and \mbox{$0$-MASH}\@.
However, in the nonadiabatic limit where the DBOC is large, $\pi$-MASH uses momentum reversal at frustrated hops, and thus recovers the good results of standard MASH\@.

% Compare FSSH results
All methods recover the correct behavior in the adiabatic limit, but FSSH and $\pi$-FSSH underestimate the %short-time 
rate (measured from the short-time plateau of the correlation function)\cite{MASHrates} in the strongly nonadiabatic regime. This error is caused by the internal inconsistency of FSSH\@.\cite{MASHrates} The \mbox{$0$-FSSH} results seem to improve on \mbox{$0$-MASH}, but this is only error cancelation: the errors due to internal inconsistency and the absence of reflection at frustrated hops have opposite signs, although they do not cancel perfectly, so the method is still not reliable.

Overall, $\pi$-FSSH and $\pi$-MASH distinguish the strongly nonadiabatic regime and improve upon \mbox{0-FSSH} and \mbox{0-MASH}, allowing for momentum reversal and recovering the respective standard FSSH and MASH results.
However, only MASH and $\pi$-MASH can capture the correct Marcus-theory behavior without requiring decoherence corrections.

\subsection{Scattering on Landau--Zener crossing}
% Scattering to describe behaviour in the energy gap
In order to better understand the rates in the strongly nonadiabatic regime, we study the behavior of trajectories with total energy within the energy gap $[-\Delta,\Delta]$ between the adiabatic states at the avoided crossing. These trajectories are especially affected by the treatment of frustrated hops.
% definition of the system
We simulate the scattering probability in a simple linear avoided-crossing model (as in Landau--Zener theory), that describes the Marcus parabolas in the vicinity of the crossing point with the diabatic potential matrix
\begin{equation}
    \hat{V}(q) = 
    \begin{pmatrix}
        -F_0 q &  \Delta \\
        \Delta & -F_1 q
    \end{pmatrix}
\end{equation}
In order to compare the results with the rate simulations, we choose $F_1 = -F_0 = \Omega\sqrt{\Lambda/2}$ with $\Omega$ and $\Lambda$ as in the previous section.

\begin{figure}
    \centering
    \includegraphics{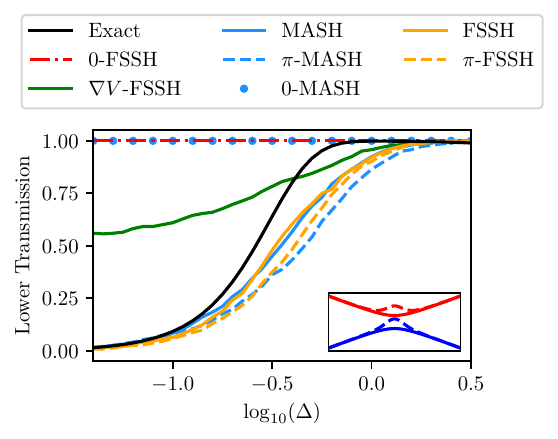}
    \caption{Scattering probability associated with the transmission on the lower adiabatic state as a function of the logarithm of the diabatic coupling $\Delta$ in a Landau--Zener system. The total energy of the incoming particle is set to be zero. The inset plots upper and lower adiabatic surfaces in (red and blue lines), with (dashed) and without DBOC for $\log_{10}(\Delta) = -0.5$.}
    \label{fig:scattering_D}
\end{figure}

% describe plot
Figure~\ref{fig:scattering_D} shows the transmission probability on the lower adiabat as a function of the diabatic coupling for trajectories with total energy equal to zero, i.e., in the middle of the gap.
% describe result: (QM, FSSH, MASH) good vs (0-FSSH) bad, Truhlar is intermediate
All methods correctly capture that the transmission probability in the adiabatic regime tends to 1. However, the predictions differ wildly in the strongly nonadiabatic regime. In this $\Delta\rightarrow 0$ limit, the exact quantum-mechanical simulation predicts that the transmission probability drops to zero, and this is reasonably well described by MASH, \mbox{$\pi$-MASH}, FSSH, and \mbox{$\pi$-FSSH}\@. This good behavior is caused by momentum reflection at frustrated hops, with dynamics similar to that described in Fig.~\ref{fig:scattering_parallel}. 
However, both \mbox{$0$-FSSH} and \mbox{$0$-MASH} incorrectly predict a transmission probability of 1 independently of the diabatic coupling.
%\red{This confirms the findings of Jain et al.\cite{Jain?} ....}

%The results of \mbox{$\nabla V$-FSSH} lie between FSSH and \mbox{$0$-FSSH}, which is reasonable since it uses both methods according to the sign of the gradient of the upper PES, which is positive for $q>0$ and negative at $q<0$. Therefore, \mbox{$\nabla V$-FSSH} reflects momentum only in half of the frustrated hops, independently of the regime.

% importance of NAC check for reflections
%This scattering model teaches the importance of considering the nonadiabatic coupling regime when deciding whether to reflect momentum or coherences in the event of frustrated hops. Comparison of the DBOC with the available kinetic energy is size-consistent and not unit-dependent. Other quantities (e.g. excited-state gradient, gradient difference etc.) would not be sufficient to discriminate between high and low nonadiabatic coupling regimes. In fact, the \mbox{$\nabla V$-FSSH} method uses the right idea to not always reflect momenta, but the wrong comparison.

These results again highlight the importance of reflecting the momentum under certain circumstances.
Note that the criterion employed by \mbox{$\nabla V$-FSSH} does not lead to reliable results here, as it only reflects the momentum in half of the frustrated hops (those with $q<0$), independently of the nonadiabatic regime.

\section{Multidimensional models}

\subsection{Pyrazine}
% Why Pyrazine is interesting
Pyrazine provides a classic test case for ultrafast relaxation processes that involve a conical intersection.\cite{SCHNEIDER1988} After photoexcitation to the second excited electronic state, pyrazine relaxes on an ultrafast timescale to the lower-energy excited state. These dynamics can be reasonably described using a three-mode linear-vibronic-coupling (LVC) model.\cite{SCHNEIDER1988} Previous work\cite{Mueller1997FSSH} showed that FSSH overdamps the oscillations of the nuclear-momentum expectation value and proposed to improve this by not reflecting the momenta at frustrated hops ($0$-FSSH).
% \cite{Xie2019LZSH} onthefly
% \cite{Mueller1999pyrazine,Thoss2000pyrazine} mapping approaches

\begin{figure}
    \centering
    \includegraphics{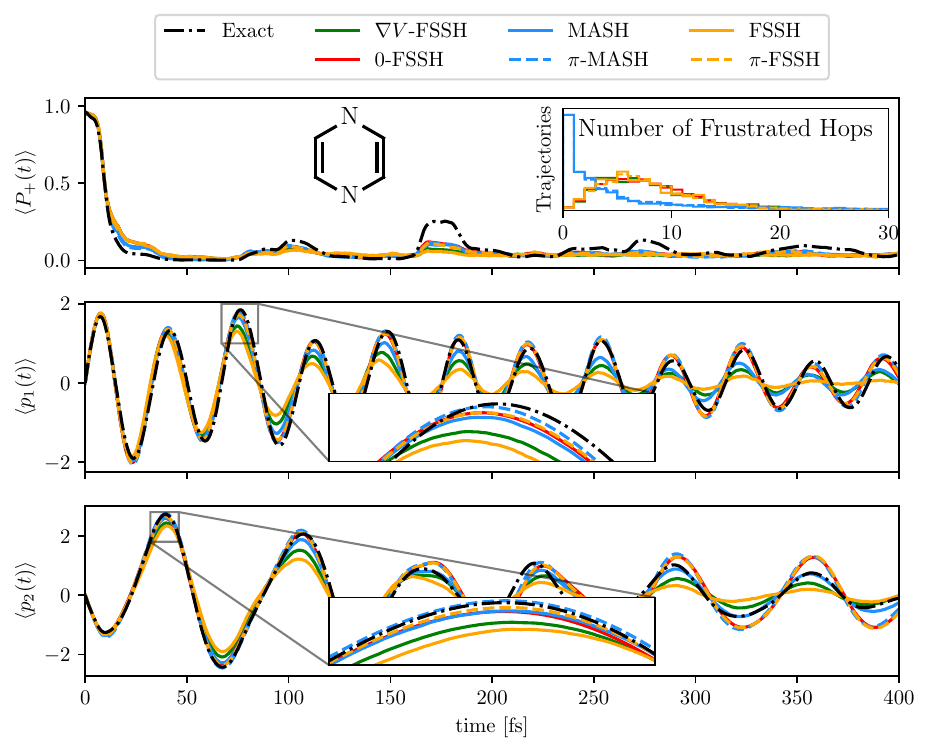} % updated image - it got worse at long time on p2, better at long time for p1
    \caption{The time-dependent population of the upper adiabatic state (S$_2$) and the nuclear momentum associated with modes 1 and 2 for the LVC model of pyrazine. The inset in the upper panel is a histogram of the number of frustrated hops encountered along the trajectories.}
    \label{fig:pyrazine}
\end{figure}

% system definition
The parameters of the system can be found in Ref.~\citenum{SCHNEIDER1988}.
The dynamics are initialized in the second-excited diabatic state with the ground-state nuclear harmonic Wigner distribution.
Accordingly, FSSH trajectories are initialized with the appropriate diabatic-state wavefunction and the active state is randomly assigned according to the adiabatic population\cite{Subotnik2016review}. 
The MASH spin vectors are sampled uniformly on the Bloch sphere and the ensemble averages take into account the appropriate weighting factors\cite{MASHreview}. The time-dependent observables plotted in Fig.~\ref{fig:pyrazine} are the adiabatic S$_2$ population $\langle P_+(t)\rangle$ and the nuclear momenta $\langle p_1(t)\rangle$, $\langle p_2(t)\rangle$ along two totally-symmetric coordinates. Exact quantum-mechanical results are obtained using a discrete variable representation (DVR)\cite{Light1985DVR}.

% results: all methods give similar excited-state populations
The decay of the adiabatic population $\langle P_+(t)\rangle$ occurs in around 10\,fs, and it is well described by all trajectory-based methods. However, they cannot correctly capture the recoherence at $\simeq 170$\,fs as this is probably a phenomenon of nuclear interference, which is neglected.

% results: frustrated hop momentum reflection causes overdamping
Instead, we focus on the time-dependent nuclear-momentum expectation values (lower two plots in Fig.~\ref{fig:pyrazine}). %MASH well reproduces the magnitude of the oscillations\cite{MASH}, whereas
It is clear that both FSSH and MASH overdamp the magnitude of the oscillations, although MASH does so to a lesser extent.\cite{MASH} Assuming the excess damping arises due to momentum reversal at frustrated hops, we study the number of frustrated hops among the trajectories, and we observe significantly different behaviors between FSSH and MASH methods (inset in upper panel of Fig.~\ref{fig:pyrazine}). In FSSH, frustrated hops occur through a stochastic algorithm, leading to a Poisson-like distribution. On the other hand, MASH dynamics are deterministic: trajectories that evolve close to the equator of the Bloch sphere experience multiple frustrated hops, while others never attempt to transition to the upper state. This algorithmic difference causes the FSSH momenta to dephase faster than MASH and artificially damps the oscillations.

% Other methods results
As M\"uller and Stock observed\cite{Mueller1997FSSH}, the \mbox{$0$-FSSH} approach resolves the problem of overdamping. Similarly, both \mbox{$\pi$-FSSH} and \mbox{$\pi$-MASH} show an increase in oscillation amplitude with respect to FSSH and MASH.
This is because the frustrated hops in \mbox{$\pi$-FSSH} lead to coherence rotation in 98\% of the attempts and to momentum reversal only in the remaining 2\%. %, such that the momementum oscillations are almost not damped by the frustrated hops.
Intriguingly, $0$-FSSH, $\pi$-FSSH and $\pi$-MASH slightly underdamp $\langle p_2(t)\rangle$ for $t>330$\,fs, but at the same time they correctly capture the oscillations of $\langle p_1(t)\rangle$, although at these long times, it is hard to disentangle the various effects.
The insets in the two lower plots show the nuclear dynamics during the first oscillations, helping to compare the methods before error accumulation. In this short-time dynamics both $\pi$-FSSH and $\pi$-MASH improve on FSSH and MASH for both nuclear modes.
The results of \mbox{$\nabla V$-FSSH} are intermediate between FSSH and \mbox{$0$-FSSH}, and are therefore less overdamped than FSSH but not as accurate as either \mbox{$0$-FSSH} or $\pi$-FSSH.
Overall, both \mbox{$\pi$-FSSH} and \mbox{$\pi$-MASH} show improvements with respect to FSSH and MASH, especially at short times where the comparison is most meaningful.

\subsection{Benzene Cation}
The three-state model of the benzene cation\cite{Koeppel1993benzene} is tested to assess the performance of \mbox{$\pi$-FSSH} in multistate systems. After photoionization to the excited diabatic state $\mathrm{\Tilde{C}\,(A_{2u})}$, the benzene cation decays to the ground state $\mathrm{\Tilde{X}\,(E_{1g})}$ via an intermediate state $\mathrm{\Tilde{B}\,(E_{2g})}$. The parameters of the five-mode vibronic-coupling model can be found in Ref.~\citenum{unSMASH}. The dynamics are initialized in the highest diabatic state with the ground-state nuclear harmonic Wigner distribution. Exact quantum-mechanical results are obtained using DVR as described in Ref.~\citenum{unSMASH}.

\begin{figure}
    \centering
    \includegraphics{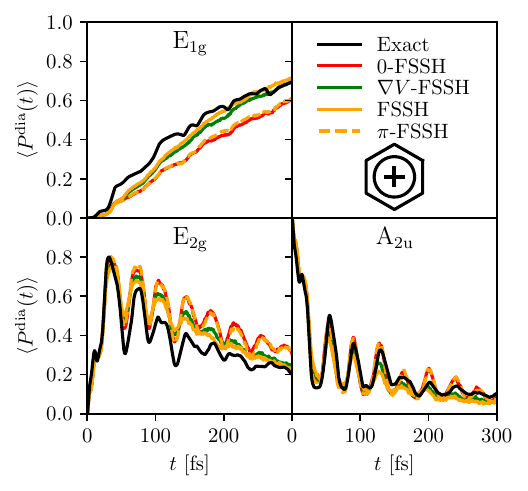} % Updated
    \caption{Time-dependent diabatic populations of the vibronic model of the benzene cation.}
    \label{fig:benzeneCation}
\end{figure}

Time-dependent diabatic populations are plotted in Fig.~\ref{fig:benzeneCation}. The exact solution shows a fast alternating exchange of population between the $\mathrm{A_{2u}}$ and $\mathrm{E_{2g}}$ states, with a slower transfer to the $\mathrm{E_{1g}}$ state. All the methods describe the population decay of $\mathrm{A_{2u}}$ 
to a reasonable approximation (bottom-right panel in Fig.~\ref{fig:benzeneCation}), although %\mbox{$0$-FSSH} and \mbox{$\pi$-FSSH} overpredict the oscillations beyond 150\,fs.
FSSH and \mbox{$\nabla V$-FSSH} show overdamped oscillations beyond 150\,fs.
The oscillations of diabatic populations are mostly caused by the nuclear motion, and thus \mbox{$0$-FSSH} and \mbox{$\pi$-FSSH} predict higher amplitudes since they do not overdamp the vibrations by reflecting the nuclear momenta at frustrated hops. In fact, in this model 95\% of the frustrated hops in \mbox{$\pi$-FSSH} lead to coherence rotation, while momentum reversal occurs in the remaining 5\%. 
For the same reason, \mbox{$0$-FSSH} and \mbox{$\pi$-FSSH} predict less damped oscillations in the population of $\mathrm{E_{2g}}$. 
%FSSH, \mbox{$\pi$-FSSH} and \mbox{$\nabla V$-FSSH} results are close to each other.
The population transfer to $\mathrm{E_{1g}}$ is underestimated to some degree by all methods. % show lower transition at intermediate times between 50\,fs and 150\,fs.
%The results of \mbox{$\nabla V$-FSSH} are intermediate between FSSH and \mbox{$0$-FSSH}, showing oscillation damping caused by frustrated hops. % and lower transmission to $\mathrm{E_{1g}}$ than FSSH.

Overall, all surface-hopping methods describe the main features of the population evolutions, but of course none of them is able to exactly reproduce the fine details of the quantum-mechanical results, that, in this case, can actually be better described using spin-mapping methods\cite{ultrafast}.
%While it is clear that FSSH is overdamped, it is hard
From these results alone, it is hard to conclude which surface-hopping method is best, but again, we see that $\pi$-FSSH offers a systematic reduction in the overdamping caused by FSSH.

\section{Conclusions}
% Define the problem and goal of the article
Multiple suggestions have been made in the literature about the treatment of nuclear momenta at frustrated hops in surface-hopping simulations.
%Up to now, no method has been able to recover at the same time detailed balance, scattering probabilities, electron-transfer rates, and vibrational dephasing.
%In this paper, we proposed the new $\pi$-FSSH and $\pi$-MASH methods that successfully simulate all these observables.
However, previous arguments were made based on the performance of a single set of observables.
In this paper, we test scattering probabilities, detailed balance, electron-transfer rates and vibrational dephasing,
which collectively highlight problems in all previous methods.
We therefore, propose the new $\pi$-FSSH and $\pi$-MASH methods, which lead to systematic improvements.
%In particular, we prove that the new methods (as well as the original MASH and FSSH)
%correctly obey detailed balance,
%as was known for MASH, but was not previously appreciated for the original FSSH.

% Population flux as main guide
The key point for the development of the new methods is to ensure that the population flux between electronic states is reversed at frustrated hops.
This condition is sufficient to ensure that the methods rigorously obey detailed balance (in an ergodic system) and recover the correct Boltzmann equilibrium distribution, as demonstrated in Appendix~\ref{app:ansatz}.
In fact, we surprisingly find that even the original FSSH method exactly obeys detailed balance (in contrast to previous claims)\cite{Schmidt2008equilibrium}, as long as frustrated hops are treated correctly.
We introduce two innovations to apply the population flux reversal in the FSSH and MASH algorithms.

% Coherence rotation to avoid momentum rescaling
First, we introduce the coherence rotation to allow population-flux reversal without momentum reflections.
This is important because the comparison to fully quantum-mechanical scattering calculations highlights that momentum reversal at frustrated hops can lead to unphysical reflections.
Additionally, simulations of vibrational dephasing\cite{Mueller1997FSSH} show a substantial reduction in overdamping after the elimination of momentum reversal.

% High and low nonadiabatic regime
Second, in order to distinguish between high and low nonadiabatic-coupling regimes, we compare the DBOC with the available kinetic energy. When the DBOC is higher than the available kinetic energy, the system is in the highly nonadiabatic regime.
In this regime, the momentum reflections at frustrated hops are necessary to recover the quantum-mechanical scattering behavior and Marcus theory.
On the other hand, when the DBOC is lower than the available kinetic energy, the system is in the low nonadiabatic-coupling regime.
In this regime, momentum reversal leads to incorrect scattering probabilities and vibrational dephasing, and should be avoided by using coherence rotations instead.
In our simulations, the DBOC is approximated using the first-order nonadiabatic coupling, such that there is no extra computational cost associated with the method. %, in this way the computational cost does not increase.
Moreover, this prescription is size-consistent by construction, since it depends only on the momentum along the nonadiabatic coupling.

% Features of the new methods
The new $\pi$-FSSH and $\pi$-MASH methods are easily implemented into standard surface-hopping algorithms with minimal changes to the code, and can be coupled to electronic-structure packages to enable on-the-fly simulations.
%Both the coherence rotation and the DBOC threshold can be implemented in standard surface hopping programs with minimum changes to the code.
Moreover, these new prescriptions may also help to improve other surface-hopping methods, such as multi-state MASH\cite{unSMASH,Runeson2023MASH,Botticelli2025}, open-quantum and partially linearized extensions of MASH,\cite{MASHRedfield,MASH-PLDM2026}
and global-flux surface hopping.\cite{Mitric2011,GFSH}

% Final remarks
For kinetic energies higher than the potential energy difference, the algorithms of \mbox{$\pi$-FSSH} and \mbox{$\pi$-MASH} do not modify the respective standard methods.
They will therefore not strongly affect the successful use of FSSH and MASH to simulate a wide range of photochemical reactions. The major improvements appear when the kinetic energy is deficient, as is common when simulating thermal nonadiabatic rates and relaxation to equilibrium populations, and in low-energy scattering; in these cases the new frustrated-hop prescription shows systematic improvements.
As they do not introduce additional computational cost, we recommend that all future FSSH and MASH simulations use the new \mbox{$\pi$-FSSH} and \mbox{$\pi$-MASH} methods.

\begin{acknowledgement}
The authors thank Kasra Asnaashari, Hannes Hoppe, Joseph Lawrence, and Jonathan Mannouch for helpful discussions and comments.
\end{acknowledgement}

\appendix

\section{Appendix: Connection of MASH to the QCLE}

One of the theoretical justifications for MASH is its strong connection to the QCLE\@.
In particular, previous work claimed that MASH and QCLE agree to first order in time for any correlation function.\cite{MASH,MASHreview}
In this work, we demonstrate that this claim is not completely true.
The only exception is for correlation functions between electronic coherences and nuclear momentum operators,
which agree only in the limit of high kinetic energy. %\cite{MASH-PLDM2026}
This clarification is important as it justifies modifying the original MASH procedure for frustrated hops, as proposed in this work. % into the \mbox{$\pi$-MASH} approach proposed here.

%In order to study the connection between MASH and QCLE, we calculate the %short-time behavior of the 
%coherence--momentum correlation function for both methods, showing that they agree to first order in time only in the limit of high kinetic energy\cite{MASH-PLDM2026}.
It is sufficient to study a one-dimensional system and generalize to multidimensional problems at the end.
The short-time limit of the QCLE correlation function is obtained from the time derivative of the momentum operator $\Dot{p}=2V_zd_{01}\hat{\sigma}_x$:\cite{Kapral1999QCLE,Kapral2015QCL}
\begin{equation} \label{C_QCLE}
    C^\mathrm{QCLE}_{\sigma_xp}(t) = \big\langle\mathrm{tr}\left[\hat{\sigma}_x p(t)\right]\big\rangle= \big\langle 4V_zd_{01}\big\rangle t + \mathcal{O}(t^2)
\end{equation}
where $\mathrm{tr}[\cdots]$ is the partial trace over the electronic degrees of freedom, 
$\hat{\sigma}_x$ is the adiabatic Pauli operator,
$\langle \cdots\rangle=\int\mathrm{d}q\,\mathrm{d}p\,\rho_\mathrm{n}(q,p)[\cdots]$ is the phase-space average weighted by the initial nuclear Wigner distribution, and $V_z$ is half the adiabatic energy gap at the geometry $q$.

To calculate the MASH version of this correlation function, we first expand the MASH equation of motions in the short-time limit (here assuming that no frustrated hops occur)
\begin{subequations}
\begin{align}
    %S_x(t) = S_x + (\frac{2pd_{01}}{m}S_z - 2V_zS_y)t\\
    %S_y(t) = S_y +  2V_zS_xt\\
    S_z(t) &\approx S_z - \frac{2pd_{01}}{m}S_xt\\
    p(t)   &\approx \big[p+F_0t\big]h(-S_z)h(-S_z(t))+\sqrt{p^2 - 4mV_z}\,h(-S_z)h(S_z(t)) \nonumber\\
           &\quad+\big[p+F_1t\big]h(S_z)h(S_z(t))+\sqrt{p^2 + 4mV_z}\,h(S_z)h(-S_z(t))
\end{align}
\end{subequations}
where $p$ is the momentum parallel to the nonadiabatic coupling, choosen to be positive without loss of generality, $F_0$ and $F_1$ are the forces on the respective PES, and we consider only the terms that can contribute at first order in time to the correlation function. The coherence--momentum MASH correlation function is:
\begin{align}
%\begin{split}
    C^\mathrm{MASH}_{\sigma_xp}(t)&=\Big\langle \int \mathrm{d}\bm{S}\,2S_x p(t) \Big\rangle %\nonumber\\
%        &=\Big\langle\int \mathrm{d}\bm{S}\,2S_x \Big[ p\,h(-S_z)h\!\Big(-S_z+\frac{2pd_{01}}{m}S_xt\Big)\nonumber\\
%               &\qquad+\sqrt{p^2 - 4mV_z}\,h(-S_z)h\!\Big(S_z-\frac{2pd_{01}}{m}S_xt\Big)\nonumber\\
%               &\qquad+p\,h(S_z)h\!\Big(S_z-\frac{2pd_{01}}{m}S_xt\Big)\nonumber\\
%               &\qquad+\sqrt{p^2 + 4mV_z}\,h(S_z)h\!\Big(-S_z+\frac{2pd_{01}}{m}S_xt\Big)\Big]\Big\rangle + \mathcal{O}(t^2)
%\end{split}
\end{align}
where $\int\mathrm{d}\bm{S}$ is the integral over the Bloch sphere, normalized as in Ref.~\citenum{MASHreview}. To solve this integral, the Bloch sphere is divided into four regions: two for trajectories not hopping, one for those hopping up, and one for those hopping down. The integral over a slice of the Bloch sphere is
\begin{align}
    \int \mathrm{d}\bm{S}\,2S_x h(S_z)h\Big(-S_z+\frac{2pd_{01}}{m}S_xt\Big) = \frac{pd_{01}}{m}t+ \mathcal{O}(t^2)
\end{align}
The other integrals over the Bloch sphere can be obtained by symmetry from the first one. The correlation function at first order in time thus becomes
\begin{align} \label{C_MASH}
    C^\mathrm{MASH}_{\sigma_xp}(t)&=\left\langle \frac{pd_{01}}{m}\left[\sqrt{p^2 + 4mV_z} -\sqrt{p^2 - 4mV_z} \right]\right\rangle t + \mathcal{O}(t^2)
\end{align}

This MASH correlation function differs in general from the QCLE result in Eq.~\ref{C_QCLE} at first order in time.
%In previous articles\cite{MASH,MASHreview} the MASH correlation function was found to agree with QCLE at first order, in that case 
This finding corrects the claim of previous work\cite{MASH,MASHreview} which used a derivation based on the impulsive force $4V_zd_{01}S_x\delta(S_z)$ caused by the hops instead of a first-order expansion of $p(t)$ in time.
The cause of the discrepancy is because $p(t)$ is not a Taylor-expandable function due to the discrete steps between states.

Nonetheless, in the limit of high kinetic energy $p^2\gg 4mV_z$ such that
\begin{align}
    \sqrt{p^2 \pm 4mV_z} \simeq p\left(1\pm\frac{2mV_z}{p^2}\right)
\end{align}
in which case,
the MASH correlation function Eq.~\ref{C_MASH} does tend to the correct QCLE result.

%
%In this limit, trajectories experience only a relatively small change in momentum when they hop, therefore $p(t)$ can be considered a continuous function. 
The MASH and the \mbox{$0$-MASH} correlation functions differ for $p^2<4mV_z$, when frustrated hops occur:
\begin{align}
    C^\text{(0)-MASH}_{\sigma_xp}(t)&= \left\langle \frac{pd_{01}}{m}\Big[ \sqrt{p^2 + 4m V_z} \pm p \Big]\right\rangle t
\end{align}
where the $+$ sign is used for MASH and $-$ for \mbox{$0$-MASH}.
The $\pi$-MASH correlation function is similar but with $\pm$ sign depending on the size of the NAC  according to Eq.~\ref{eq:criterion}.

Systems with multiple nuclear dimensions can be reduced to a single dimensional system by projection along the nonadiabatic coupling. The component of the momentum parallel to the nonadiabatic coupling is rescaled as in a one-dimensional system, while the orthogonal component of the momentum is not modified during the hop.

In summary, neither MASH nor \mbox{$0$-MASH} recover the QCLE exactly, except in the limit of high kinetic energy.
%Therefore, there is no formal reason not to replace MASH with \mbox{$\pi$-MASH}, which, as we argued in this work, leads to systematically improved results.
We therefore conclude that %there are no theoretical advantages or disadvantages of MASH, $\pi$-MASH or 0-MASH with respect to the connection to the QCLE in the short-time limit.
the mathematical properties of the short-time limits cannot be used to 
select between MASH, $\pi$-MASH or 0-MASH\@.
However, as we demonstrate in the main text of the paper, there are improved results in the longer-time behavior of $\pi$-MASH, which is thus our recommended method.

\section{Appendix: Detailed balance in Surface Hopping} \label{app:ansatz}
In this section we study the phase-space distribution defined in Eq.~\ref{eq:ansatz} and show that it is stationary under the surface-hopping time evolution. Moreover, we demonstrate that it satisfies the Boltzmann distribution between the electronic states.
In particular, at equilibrium, the partial derivative should be zero $\partial\mathcal{P}_i/\partial t=0$, and we will show that the ansatz satisfies this condition. The partial time-derivative of the phase-space distribution $\partial\mathcal{P}_i/\partial t$ at given phase-space point $(\mathbf{q}, \mathbf{p}, \rho)$ can be calculated by analyzing the trajectories that evolve classically on the $i$-th PES and the trajectories that attempt to hop (either successfully or frustrated).
\begin{align}
\begin{split}
    \frac{\partial\mathcal{P}_i}{\partial t} &= -\Dot{\mathbf{q}}\frac{\partial\mathcal{P}_i}{\partial \mathbf{q}}
    -\Dot{\mathbf{p}}\frac{\partial\mathcal{P}_i}{\partial \mathbf{p}}
    - \Dot{\rho}_{ii}\frac{\partial\mathcal{P}_i}{\partial \rho_{ii}}+\\
    &+\sum_{j\neq i}^N 
    \big[-T_{i\rightarrow j}(\mathbf{q},\mathbf{p},\rho)\mathcal{P}_i(\mathbf{q},\mathbf{p},\rho)
    +T_{j\rightarrow i}(\mathbf{q},\Tilde{\mathbf{p}},\rho)\mathcal{P}_j(\mathbf{q},\Tilde{\mathbf{p}},\rho)\big]
    \mathcal{H}_{i\rightarrow j}(\mathbf{q},\mathbf{p})
    \\
    &+\sum_{j\neq i}^N 
    \left[-T_{i\rightarrow j}(\mathbf{q},\mathbf{p},\rho)\mathcal{P}_i(\mathbf{q},\mathbf{p},\rho)
    +T_{i\rightarrow j}(\Bar{\mathbf{q}},\Bar{\mathbf{p}},\Bar{\rho})\mathcal{P}_i(\Bar{\mathbf{q}},\Bar{\mathbf{p}},\Bar{\rho})\right]
    \left[1-\mathcal{H}_{i\rightarrow j}(\mathbf{q},\mathbf{p})\right]
\end{split}
\end{align}
where the first two terms account for the classical evolution on the $i$-th PES, the third term accounts for the change of the electronic population, the fourth accounts for trajectories successfully hopping from the current state $\vert i\rangle$ to the state $\vert j\rangle$ and vice versa, and the fifth accounts for the frustrated hops. 
$\Tilde{\mathbf{p}}$ is the momentum that after a successful hop from state $j$ to state $i$ is rescaled to $\mathbf{p}$, while $\Bar{\mathbf{q}}$, $\Bar{\mathbf{p}}$, and $\Bar{\rho}$ are the variables before a frustrated hop to the coordinates $\mathbf{q}$, $\mathbf{p}$, $\rho$. $N$ is the number of electronic states, and $\mathcal{H}_{i\rightarrow j}(\mathbf{q},\mathbf{p})$ is 1 if the hop from state $\vert i\rangle$ to state $\vert j\rangle$ is allowed at coordinates $\mathbf{q}$, $\mathbf{p}$, and 0 otherwise. By substitution of the fewest-switches transition probability from Eq.~\ref{eq:FSSH_jump_prob} and the population derivative from Eq.~\ref{eq:population_derivative} we obtain
\begin{align}
\begin{split}
    \frac{\partial\mathcal{P}_i}{\partial t} &= -\frac{\mathbf{p}}{m}\left[-\beta\frac{\partial V_i}{\partial \mathbf{q}}\right]\mathcal{P}_i
    -\left[-\frac{\partial V_i}{\partial \mathbf{q}}\right]\left[-\beta\frac{\mathbf{p}}{m}\right]\mathcal{P}_i
    - \left[\sum_j^NB_{ij}(\mathbf{q},\mathbf{p},\rho)\right]\frac{\mathcal{P}_i(\mathbf{q},\mathbf{p},\rho)}{\rho_{ii}}+\\
    &+\sum_{j\neq i}^N 
    \left[\frac{R[B_{ij}(\mathbf{q},\mathbf{p},\rho)]}{\rho_{ii}}\mathcal{P}_i(\mathbf{q},\mathbf{p},\rho)
    -\frac{R[B_{ji}(\mathbf{q},\Tilde{\mathbf{p}},\rho)]}{\rho_{jj}}\mathcal{P}_j(\mathbf{q},\Tilde{\mathbf{p}},\rho)\right]
    \mathcal{H}_{i\rightarrow j}(\mathbf{q},\mathbf{p})
    \\
    &+\sum_{j\neq i}^N
    \left[\frac{R[B_{ij}(\mathbf{q},\mathbf{p},\rho)]}{\rho_{ii}}\mathcal{P}_i(\mathbf{q},\mathbf{p},\rho)
    -\frac{R[B_{ij}(\Bar{\mathbf{q}},\Bar{\mathbf{p}},\Bar{\rho})]}{\rho_{ii}}\mathcal{P}_i(\Bar{\mathbf{q}},\Bar{\mathbf{p}},\Bar{\rho})\right]
    \left[1-\mathcal{H}_{i\rightarrow j}(\mathbf{q},\mathbf{p})\right]
\end{split}
\label{eq:phase_space_derivative}
\end{align}
where $R(x)=\max\{x,0\}$ is the ramp function. Note that $B_{ji}(\mathbf{q},\Tilde{\mathbf{p}},\rho)$ has the same sign as $-B_{ij}(\mathbf{q},\mathbf{p},\rho)$: after a successful hop the population flux does not change sign. Moreover, due to energy conservation $\mathcal{P}_j(\mathbf{q},\Tilde{\mathbf{p}},\rho)/\rho_{jj}=\mathcal{P}_i(\mathbf{q},\mathbf{p},\rho)/\rho_{ii}$. This equation holds for a phase-space volume $\mathrm{d}\mathbf{q}\,\mathrm{d}\mathbf{p}\,\mathrm{d}\rho$, it is important to consider that the trajectories from surface $j$ arrive from a different point which has phase-space volume $\mathrm{d}\mathbf{q}\,\mathrm{d}\Tilde{\mathbf{p}}\,\mathrm{d}\rho$ and it is possible to demonstrate that $p\,\mathrm{d}p=\Tilde{p}\,\mathrm{d}\Tilde{p}$ where $p$ and $\Tilde{p}$ are the momenta in the rescaling direction. This property is valid either when rescaling the momentum along the nonadiabatic coupling vector or by isotropic rescaling of the total kinetic energy. Because of this, the population flux satisfies
\begin{align}
    B_{ji}(\mathbf{q},\Tilde{\mathbf{p}},\rho)\,\mathrm{d}\Tilde{\mathbf{p}} = -B_{ij}(\mathbf{q},\mathbf{p},\rho)\,\mathrm{d}\mathbf{p}
\end{align}
Using any of the prescriptions in Sec.~2.2 the population flux at frustrated hops is reversed, leading to $B_{ij}(\Bar{\mathbf{q}},\Bar{\mathbf{p}},\Bar{\rho}) = - B_{ij}(\mathbf{q},\mathbf{p},\rho)$. Moreover, using either momentum reflection or coherence rotation at frustrated hops, the phase-space distribution does not change $\mathcal{P}_i(\Bar{\mathbf{q}},\Bar{\mathbf{p}},\Bar{\rho})=\mathcal{P}_i(\mathbf{q},\mathbf{p},\rho)$. The position-rescaling procedure would work, but only with the additional constraint to conserve the energy of the system. Applying these substitutions in Eq.~\ref{eq:phase_space_derivative} the time-derivative of the phase-space distribution becomes zero. 

%\begin{align}
%\begin{split}
%    \frac{\partial\mathcal{P}_i}{\partial t} &= 
%    - \left[\sum_j^NB_{ij}(\mathbf{q},\mathbf{p},\rho)\right]\frac{\mathcal{P}_i(\mathbf{q},\mathbf{p},\rho)}{\rho_{ii}}+\\
%    &+\sum_{j\neq i}^N\left\{ 
%    \frac{B_{ij}(\mathbf{q},\mathbf{p},\rho)}{\rho_{ii}}\mathcal{P}_i(\mathbf{q},\mathbf{p},\rho)
%    \mathcal{H}(\mathbf{q},\mathbf{p})+
%    \frac{B_{ij}(\mathbf{q},\mathbf{p},\rho)}{\rho_{ii}}\mathcal{P}_i(\mathbf{q},\mathbf{p},\rho)
%    \left[1-\mathcal{H}(\mathbf{q},\mathbf{p})\right]
%    \right\}\\&=0
%\end{split}
%\end{align}
%
Therefore, we demonstrated that the ansatz in Eq.~\ref{eq:ansatz} is indeed an equilibrium distribution under the fewest-switches equations of motion. Moreover, it leads to the correct Boltzmann distribution of the active states
\begin{align}
    \frac{1}{\mathcal{Z}}\int\mathrm{d}\mathbf{q}\mathrm{d}\mathbf{p}\mathrm{d}\rho\,\mathcal{P}_i(\mathbf{q},\mathbf{p},\rho)= \frac{z_i}{\sum_iz_i}
\end{align}
where $z_i$ is the partition function of the active state $i$. However, the electronic populations do not recover the Boltzmann distribution, in fact every state has a minimum population of $1/(N+1)$ at any temperature.
\begin{align}
    \langle \rho_{ii} \rangle=\frac{1}{\mathcal{Z}}\sum_j\int\mathrm{d}\mathbf{q}\mathrm{d}\mathbf{p}\mathrm{d}\rho\,\rho_{ii}\mathcal{P}_j(\mathbf{q},\mathbf{p},\rho)= \frac{1}{N+1}\left[1+\frac{z_i}{\sum_iz_i}\right]
\end{align}

The ansatz in Eq.~\ref{eq:ansatz} can be used to demonstrate a detailed balance for other surface hopping methods, such as the global flux surface hopping (GFSH)\cite{Mitric2011,GFSH}. In GFSH the transition probabilities $T_{i\rightarrow j}$ are calculated according to the population derivatives $\Dot{\rho}_{ii}$ and not from the population fluxes $B_{ij}$. Therefore, this method recovers detailed balance only when the momentum is rescaled in the subspace spanned by all the nonadiabatic-coupling vectors. Decoherence corrections modify the dynamics described in Eq.~\ref{eq:phase_space_derivative} and may therefore break detailed balance. In fact, the derivations in this Section can be a guide to develop decoherence corrections that do not destroy this important property of the dynamics.

\footnotesize
\setstretch{1.0}
\setlength{\bibsep}{0pt plus 0.3ex}
\bibliography{references,addition} % please do not edit references.bib (as it will be automatically updated), so add your own references to addition.bib

\end{document}